\documentclass[twocolumn]{aastex701}
\usepackage{amsmath}
\usepackage{placeins}
\usepackage{bm}

\newcommand{\iout}{i_\mathrm{outer}}
\newcommand{\ioutj}{i_{\mathrm{outer},j}}
\defcitealias{2020AJ....159...38M}{MWK2020}
\graphicspath{{figs/}{./}}

\begin{document}

\title{Mutual Orbital Inclinations between Cold Jupiters and Inner Super-Earths from Gaia DR4}

\author[0000-0003-1298-9699]{Kento Masuda}
\affiliation{Department of Earth and Space Science, Graduate School of Science, Osaka University, Osaka, Japan}
\email{kmasuda@ess.sci.osaka-u.ac.jp}

\begin{abstract}

We study 13 systems with short-period transiting super-Earths ($R_{\rm p}<4\,R_\oplus$, $P_{\rm in}<30$~days) and outer companions ($P_{\rm out}=1.4$--$6.3$~yr) with orbital solutions in Gaia Data Release 4, at least 10 of which are likely giant planets based on their estimated masses.
Astrometry constrains the orientation of each outer orbital plane, while transits imply nearly edge-on inner orbits.
We infer the underlying distribution of inner--outer mutual inclinations assuming a von Mises--Fisher distribution characterized by a width $\sigma$, while marginalizing over the unknown relative nodal longitude and accounting for measurement uncertainties.
From all 13 systems, we infer a population width of $\sigma=15^{+5}_{-3}$ deg (68\% credible interval), indicating that such systems tend to be coplanar, though less so than the Solar System.
Individual systems exhibiting substantial misalignments ($\gtrsim20^\circ$) all have eccentric outer orbits ($e\gtrsim0.3$), suggesting that larger mutual inclinations are associated with dynamical excitation of outer giants.
Splitting the sample by inner transit multiplicity, we infer $\sigma=2.9^{+2.7}_{-1.4}\,\mathrm{deg}$ from the five systems with multiple inner planets detected in transit and $\sigma=24^{+19}_{-7}\,\mathrm{deg}$ from the eight with only one such planet.
These widths quantitatively agree with those inferred by \citet{2020AJ....159...38M}, who combined the Doppler occurrence rate of cold Jupiters outside super-Earths with the number of Kepler systems in which both were detected in transit.
The eccentricity--misalignment association and the dependence on transit multiplicity suggest a link between the dynamical excitation of outer giant planets and the architecture of their inner systems, perhaps through perturbations by the outer giants or a common dynamical process affecting both orbits.

\end{abstract}

\keywords{\uat{Exoplanet systems}{484} --- \uat{Exoplanet dynamics}{490} --- \uat{Extrasolar gaseous giant planets}{509} --- \uat{Super Earths}{1655} --- \uat{Space astrometry}{1541} --- \uat{Transit photometry}{1709}}


\section{Introduction}

The presence of giant planets outside the smaller inner planets in the Solar System provides an important observational constraint on theories of planet formation \citep[e.g.,][]{1985prpl.conf.1100H,Pollack_1996,2004ApJ...604..388I}. Curiously, a similar configuration appears common in exoplanetary systems: about one third of systems with close-in super-Earths also host outer cold Jupiters \citep{2018AJ....156...92Z,2019AJ....157...52B}, compared with the $\sim10\%$ occurrence rate for cold Jupiters around Sun-like stars in general \citep[e.g.,][]{2008PASP..120..531C,Rosenthal_2022}.

The near coplanarity of the Solar System is another key feature reflecting formation in a flat protoplanetary disk, but this may not be the norm in exoplanetary systems. \citet*[][hereafter MWK2020]{2020AJ....159...38M} combined Doppler estimates of the cold-Jupiter occurrence rate in systems with inner super-Earths with the number of {\it transiting} cold Jupiters in the Kepler super-Earth sample to estimate the inner--outer mutual inclination distribution.\footnote{\citetalias{2020AJ....159...38M} also discussed the fraction of cold Jupiters with inner super-Earths, for which published estimates differ \citep[e.g.,][]{2018AJ....156...92Z,2018A&A...615A.175B}. This fraction
depends on the overall cold Jupiter occurrence rate that can vary with the stellar sample. However, their inference of the mutual inclinations relies only on the occurrence rate of cold Jupiters outside super-Earths, which has been
measured more directly \citep{2018AJ....156...92Z,2019AJ....157...52B}, and so is not affected by the uncertainty in the reverse probability.}
They found a characteristic width of $\sigma=11.8^{+12.7}_{-5.5}\,\mathrm{deg}$ (68\% confidence) for the mutual inclination distribution, suggesting that these systems are rather coplanar, though somewhat less so than the Solar System. 
\citetalias{2020AJ....159...38M} further presented evidence that inner--outer coplanarity is linked to the coplanarity of the inner systems. They found $\sigma=3.9^{+4.8}_{-2.1}\,\mathrm{deg}$ for systems with multiple inner planets detected in transit (transit multis) and $\sigma>23^\circ$ for those with only one (transit singles), both at 68\% confidence. This difference reflects the higher fraction of transit multis with a detected transiting cold Jupiter. 
Subsequent studies combining radial velocities with Hipparcos--Gaia astrometry have found substantial inner--outer misalignments in individual systems such as $\pi$~Men \citep{Xuan_2020,Damasso_2020,De_Rosa_2020}.
Using the same approach, \citet{Xiao__2026} found independent support for the overall preference for inner--outer coplanarity inferred by \citetalias{2020AJ....159...38M}.

The inference of \citetalias{2020AJ....159...38M} relies on the veracity of outer transiting ``cold Jupiters,'' which show only one or two transits during the Kepler mission \citep{2019AJ....157..218K}.\footnote{We queried Gaia DR4 and found orbital solutions consistent with stellar companions for 3 of the 66 hosts in the clean sample of \citet{2019AJ....157..218K} and for 14 of the 34 hosts excluded by their vetting. If all 34 excluded hosts are stellar binaries and the same detection efficiency applies to both samples, $3/(14/34)\simeq7.3$ hosts, or about 11\% of the clean sample, would have stellar companions. This very crude estimate for the false-positive probability is not alarmingly high, although its quantitative impact on the mutual inclination analysis is less clear.}
The analysis is further limited by the small number of such companions and by the weak constraints on their orbital eccentricities, an important signature of dynamical evolution.

Gaia Data Release 4 (DR4) \citep{2016A&A...595A...1G,DR4-DPACP-297} offers a complementary opportunity to probe inner--outer alignment more directly, as astrometric measurements constrain orbital inclinations even for non-transiting outer companions \citep{sahlmann2026gaiadatarelease4}.
Here we use these measurements to study 13 long-period companions to stars with at least one close-in transiting super-Earth detected by Kepler, K2, or TESS (Section~\ref{sec:sample}).
We find a preference for inner--outer alignment in the full sample and a narrower mutual inclination distribution for transit multis than for transit singles (Sections~\ref{sec:simple-calculation} and~\ref{sec:analysis}), in agreement with \citetalias{2020AJ....159...38M}.
We also examine the relation between outer orbital eccentricity and inner--outer misalignment and discuss how the dynamical excitation of outer giants may be linked to the architecture of the inner systems (Section~\ref{sec:discussion}).

\section{Sample}\label{sec:sample}

\begin{deluxetable*}{llrlcrrrrr}[ht!]
\tabletypesize{\footnotesize}
\setlength{\tabcolsep}{2.0pt}
\tablewidth{0pt}
\tablecaption{Orbital solutions for outer companions to systems with inner transiting planets\label{ref:sample}}
\tablehead{
  \colhead{Host} & \colhead{Inner} & \colhead{Gaia DR4} & \colhead{Gaia} &
  \colhead{Solution} & \colhead{$P$} & \colhead{$e$} & \colhead{$\iout$} & \colhead{Companion} & \colhead{$\Delta i$} \\
  \colhead{} & \colhead{system} & \colhead{source ID} & \colhead{ASOI} &
  \colhead{} & \colhead{(d)} & \colhead{} & \colhead{(deg)} & \colhead{mass ($M_{\rm Jup}$)} & \colhead{(deg)}
}
\startdata
WASP-132 & transit multi & 6099012478412247296 & 07523 & O-S & $1721\pm224$ & $0.19\pm0.22$ & $89.4\pm5.6$ & $5.2\,[4.7,5.6]$ & $0.6^{+5.6}_{-0.6}$ \\
 &  &  &  & Lit.\,(1) & $1816.6\pm44.4$ & $0.120\pm0.078$ & \nodata & $5.16\pm0.52$\tablenotemark{a} & \nodata \\[4pt]
K2-284\tablenotemark{\ensuremath{\dagger}} & transit single & 3413793491812093824 & 00394 & O & $1681\pm250$ & $0.19\pm0.11$ & $90.6\pm6.0$ & $[6.0,515.7]$ & $0.6^{+6.0}_{-0.6}$ \\[4pt]
TOI-1736 & transit single & 541725187117160960 & 01388 & O & $567\pm20$ & $0.16\pm0.41$ & $89.1\pm10.4$ & $[8.1,1174.6]$ & $0.9^{+10.4}_{-0.9}$ \\
 &  &  &  & Lit.\,(2) & $570.1\pm0.7$ & $0.362\pm0.003$ & $69^{+15}_{-17}$ & $8.7^{+1.5}_{-0.6}$ & $21^{+17}_{-15}$ \\[4pt]
TOI-1260 & transit multi & 1053809778428567680 & 00114 & O & $1595\pm195$ & $0.57\pm0.17$ & $88.1\pm4.0$ & $2.8\,[2.6,3.1]$ & $1.9^{+4.0}_{-1.9}$ \\[4pt]
TOI-1533 & transit multi & 1998672961158273024 & 00578 & A & $2290\pm189$ & $0.000\pm0.002$ & $88.1\pm4.0$ & $9.1\,[8.4,9.6]$ & $1.9^{+4.0}_{-1.9}$ \\[4pt]
TOI-929 & transit single & 5044287532642519680 & 07321 & O-S & $1644\pm201$ & $0.06\pm0.26$ & $92.0\pm7.5$ & $2.1\,[2.0,2.4]$ & $2.0^{+7.5}_{-2.0}$ \\[4pt]
TIC 390586021 & transit multi & 6181420703109363712 & 00612 & O & $828\pm10$ & $0.54\pm0.09$ & $96.6\pm3.5$ & $9.9\,[9.2,10.5]$ & $6.6\pm3.5$ \\[4pt]
HD 50554 & transit multi & 3380479015342121600 & 06751 & A & $1278\pm50$ & $0.35\pm0.17$ & $81.4\pm5.2$ & $[3.6,1009.3]$ & $8.6\pm5.2$ \\
 &  &  &  & Lit.\,(3) & $1240.0^{+7.0}_{-8.4}$ & $0.482\pm0.015$ & $61\pm12$ & $5.85^{+0.90}_{-0.52}$ & $29\pm12$ \\[4pt]
TOI-756\tablenotemark{\ensuremath{\dagger}} & transit single & 6129327525817451648 & 06194 & O & $1389\pm56$ & $0.56\pm0.18$ & $109.6\pm6.6$ & $[4.1,416.0]$ & $19.6\pm6.6$ \\[4pt]
HD 137496 & transit single & 6258810550587404672 & \nodata & A & $499\pm11$ & $0.67\pm0.93$ & $109.9\pm15.8$ & \nodata & $19.9\pm15.8$ \\
 &  &  &  & Lit.\,(4) & $479.9^{+1.1}_{-1.0}$ & $0.477\pm0.004$ & \nodata & $7.66\pm0.11$\tablenotemark{a} & \nodata \\[4pt]
Kepler-94 & transit single & 2119602202081351168 & 00667 & O & $804\pm15$ & $0.53\pm0.17$ & $112.5\pm5.7$ & $11.0\,[9.7,12.3]$ & $22.5\pm5.7$ \\
 &  &  &  & Lit.\,(5) & $816.4\pm0.7$ & $0.34593(24)$ & \nodata & $8.89\pm0.12$\tablenotemark{a} & \nodata \\[4pt]
HD 39091 & transit single & 4623036865373793408 & 07588 & O-S & $2249\pm268$ & $0.626\pm0.032$ & $63.8\pm2.3$ & $[10.5,1045.4]$ & $26.2\pm2.3$ \\
($\pi$ Men) &  &  &  & Lit.\,(6) & $2089.0\pm0.4$ & $0.637\pm0.002$ & $51.1^{+3.0}_{-2.8}$ & $12.4\pm0.3$ & $38.9^{+2.8}_{-3.0}$ \\[4pt]
TOI-5614\tablenotemark{\ensuremath{\dagger}} & transit single & 1682986856243884032 & 01041 & A & $899\pm33$ & $0.64\pm0.23$ & $142.2\pm25.9$ & $[5.7,581.9]$ & $52.2\pm25.9$
\enddata
\tablecomments{ASOI is the Gaia astrometric planet candidate ID. O and A denote \texttt{Orbital} and \texttt{OrbitalAlternative}. The suffix -S indicates the supplementary NSS catalog. The Gaia row for each host gives the astrometric orbit used to order the table and the mass from the NSS mass table, where available: brackets enclose its 16th and 84th percentiles.
Each literature row (Lit.) gives one published solution for the same companion. For $\pi$~Men~b we give the prograde solution. For each measured inclination we give $\Delta i=|90^\circ-\iout|$ and map the reported inclination interval through the same transformation.}
\tablerefs{(1) \citet{Grieves_2025}, (2) \citet{Martioli_2023}, (3) \citet{Xiao_2023}, (4) \citet{Azevedo_Silva_2022}, (5) \citet{2024ApJS..270....8W}, (6) \citet{Piccinini_2026}.}
\tablenotetext{a}{RV minimum mass $M\sin\iout$.}
\tablenotetext{\dagger}{The Gaia mass range extends to stellar masses, and no RV mass measurement is available for the outer companion.}
\end{deluxetable*}

\subsection{Sample Selection}

To identify systems with both a close-in transiting super-Earth and a long-period companion, we cross-matched the Kepler, K2, and TESS samples of transiting planet hosts with Gaia DR4. We drew the parent samples from the Planetary Systems Composite Parameters table of the NASA Exoplanet Archive \citep{2013PASP..125..989A}, using the catalog as of 2026 December 2. For the Kepler prime mission, we selected all 1,979 hosts of confirmed transiting planets discovered by Kepler or assigned an official Kepler name, regardless of planet period or radius. For TESS and K2, we required at least one confirmed transiting planet discovered by the respective mission with a measured radius of $1$--$4\,R_\oplus$. This gave 461 TESS hosts and 327 K2 hosts.

For these hosts, we searched the main and supplementary Gaia DR4 non-single-star catalogs for astrometric orbital solutions with $1<P/\mathrm{yr}<30$.
To obtain reference positions, we looked up the Gaia DR3 source IDs listed in the NASA Exoplanet Archive and used the listed DR2 IDs when no DR3 match was available. When neither ID yielded a match, we searched DR3 around the archive position.
We propagated the reference positions to J2017.5 using proper motions when available and searched for Gaia DR4 sources within $2\arcsec$. We required a unique counterpart within $0.25\arcsec$ with a $G$ magnitude within 0.5 mag of the reference value.
This identified 1,932 Kepler hosts, 327 K2 hosts, and 459 TESS hosts, with a median absolute $G$-magnitude difference of 0.017 mag. No DR4 source within $2\arcsec$ of any of the 49 targets without such counterparts had an orbital solution in this period range.

We found orbital solutions in this period range for 17 hosts (5 Kepler, 2 K2, and 10 TESS).
We excluded four Kepler systems for which the lower mass estimate in the Gaia companion-mass catalog was at least $80\,M_{\rm Jup}$.
All 13 remaining hosts had DR3 references, with $G_{\rm DR4}-G_{\rm DR3}$ ranging from $+0.013$ to $+0.027$ mag. Table~\ref{ref:sample} lists one Gaia astrometric solution for each outer companion and one literature solution for each of the six companions with RV confirmation.
For the six companions with both \texttt{Orbital} \citep{DR4-DPACP-216} and \texttt{OrbitalAlternative} \citep{sahlmann2026gaiadatarelease4} solutions, we use the standard \texttt{Orbital} solution in Table~\ref{ref:sample}. The two estimates of $\iout$ differ by less than $0.5^\circ$ in every case. Table~\ref{tab:gaia-orbits} in the Appendix compares the available Gaia orbital solutions for all 13 companions.

As a minimal check on the catalog inclinations, we also performed our own fits to the Gaia DR4 epoch astrometry \citep{DR4-DPACP-208} for all 13 systems, using the \texttt{jnkepler} package \citep{2024AJ....168..294M} to compute the Keplerian orbits.
For all 13 systems, the catalog inclination in Table~\ref{ref:sample} falls within the central 68\% credible interval from our fit.
For TOI-1736, this comparison uses the solution near the catalog period, as the epoch astrometry also admits longer periods.

\subsection{Sample Properties}

We divided the sample into transit singles and transit multis (Table~\ref{ref:sample}) based on the inner transit signals listed in Table~\ref{tab:inner-planets}.
For TIC~390586021, we also counted the 7.96-day transit candidate reported by \citet{2026MNRAS.548ag512L}, which is absent from the TOI catalog used here, and thus classified the system as a transit multi.
Eight of the 13 hosts are transit singles and five are transit multis.
The inner transiting planets in our sample have periods of 1.01--28.07 days, and all 13 hosts have at least one confirmed transiting planet that meets the radius and period criteria for an inner super-Earth adopted by \citetalias{2020AJ....159...38M} ($1$--$4\,R_\oplus$, $P<130$ days). Those authors excluded systems with a transiting planet larger than $4\,R_\oplus$ in this period range because cold Jupiters may occur more frequently around such hosts. Our inclination analysis uses the measured Gaia orbits directly and is independent of this occurrence rate, so we retain WASP-132 and TOI-1533 in the sample.

\begin{deluxetable*}{llcrrll}[!ht]
\tabletypesize{\small}
\tablewidth{0pt}
\tablecaption{Inner transiting planets and candidates\label{tab:inner-planets}}
\tablehead{
  \colhead{Host} & \colhead{Inner system} & \colhead{Planet} &
  \colhead{$P_{\rm in}$} & \colhead{$R_{\rm p}$} & \colhead{Status} & \colhead{Ref.} \\
  \colhead{} & \colhead{} & \colhead{} &
  \colhead{(days)} & \colhead{($R_\oplus$)} & \colhead{} & \colhead{}
}
\startdata
WASP-132              & transit multi  & c &  1.012 &   1.84 & Confirmed & (1) \\
                      &        & b &  7.134 &  10.10 & Confirmed & (1) \\[4pt]
K2-284                & transit single & b &  4.795 &   2.78 & Confirmed & (2) \\[4pt]
TOI-1736              & transit single & b &  7.073 &   3.18 & Confirmed & (3) \\[4pt]
TOI-1260              & transit multi  & b &  3.127 &   2.41 & Confirmed & (4) \\
                      &        & c &  7.493 &   2.76 & Confirmed & (4) \\
                      &        & d & 16.608 &   3.12 & Confirmed & (4) \\[4pt]
TOI-1533              & transit multi  & b &  3.646 &   2.89 & Confirmed & (5) \\
                      &        & c &  8.064 & $>7.50$ & Confirmed & (5) \\[4pt]
TOI-929               & transit single & b &  5.830 &   2.69 & Confirmed & (6) \\[4pt]
TIC 390586021         & transit multi  & b   &  2.747 &   2.86 & Confirmed & (6) \\
                      &        & .02 &  7.960 &   2.92 & Candidate & (6) \\[4pt]
HD 50554              & transit multi  & c &  5.969 &   1.31 & Confirmed & (7) \\
                      &        & d & 28.069 &   1.41 & Confirmed & (7) \\[4pt]
TOI-756               & transit single\tablenotemark{a} & b &  1.239 &   2.81 & Confirmed & (8) \\[4pt]
HD 137496             & transit single & b &  1.621 &   1.31 & Confirmed & (9) \\[4pt]
Kepler-94             & transit single & b &  2.508 &   3.51 & Confirmed & (10) \\[4pt]
HD 39091 ($\pi$ Men)  & transit single\tablenotemark{b} & c &  6.268 &   2.11 & Confirmed & (11) \\[4pt]
TOI-5614              & transit single & b &  4.172 &   3.22 & Confirmed & (6)
\enddata
\catcode`\&=12\relax 
\tablecomments{Periods, radii, and status for the confirmed planets are from the Planetary Systems Composite Parameters table of the NASA Exoplanet Archive \citep{2013PASP..125..989A}, as of 2026 December 2. References give the sources of the periods and radii. The radius of TOI-1533~c is a lower limit.}
\tablerefs{(1) \citet{Grieves_2025}, (2) \citet{2018AJ....156..302D}, (3) \citet{2024ApJS..272...32P}, (4) \citet{2023MNRAS.519.1437L}, (5) \citet{2026A&A...713A..22M}, (6) \citet{2026MNRAS.548ag512L}, (7) \citet{2026AJ....172...72L}, (8) \citet{2025A&A...702A.138P}, (9) \citet{Azevedo_Silva_2022}, (10) \citet{2014ApJS..210...20M}, (11) \citet{2026AJ....172..159L}.}
\tablenotetext{a}{TOI-756 also hosts a non-transiting RV planet, TOI-756~c ($P\simeq149$ days). A long-term RV trend remains after accounting for planets b and c \citep{2025A&A...702A.138P}. This trend may be due to the outer companion detected by Gaia.}
\tablenotetext{b}{RV observations indicate an additional planet, $\pi$~Men~d ($P\simeq124$ days), for which no transit has been detected \citep{2022AJ....163..223H,2026AJ....172..159L}.}
\end{deluxetable*}

Twelve of the 13 outer companions have Gaia astrometric planet candidate (Gaia-ASOI) designations \citep{DR4-DPACP-292}. The exception is HD~137496~c, whose radial-velocity (RV) orbit was reported by \citet{Azevedo_Silva_2022}. Six of the 13 companions have published RV orbits, and Table~\ref{ref:sample} lists their orbital parameters and mass estimates from the literature alongside the Gaia solutions.

Taken together, the Gaia and literature measurements support planetary masses for 10 of the 13 outer companions. 
For six, the Gaia mass ranges lie below $13\,M_{\rm Jup}$. For three others (TOI-1736~c, HD~50554~b, and $\pi$~Men~b), the Gaia ranges extend to stellar masses, but published analyses combining RV and astrometric data yield planetary masses. HD~137496~c has no mass estimate in the Gaia companion-mass catalog, but its RV minimum mass and Gaia inclination are consistent with a giant planet.
The masses of the remaining three companions, around K2-284, TOI-756, and TOI-5614, are ambiguous. In Section~\ref{sec:robustness}, we check how excluding these three systems affects our results.

\section{Simple Calculation}\label{sec:simple-calculation}

Table~\ref{ref:sample} orders the systems by $\Delta i = |90^\circ - \iout|$ for the Gaia solution of each host (last column), the departure of the outer orbit from edge-on. For an edge-on inner orbit, $\Delta i$ is the smallest possible mutual inclination given the unknown relative longitude of the ascending nodes.
The mean $\Delta i$, a crude point estimate of the typical mutual inclination, is $12.6^\circ$ for the full sample, $3.9^\circ$ for transit multis, and $18.0^\circ$ for transit singles.
Among the five transit multis, the largest measured departure from edge-on is about $9^\circ$. The largest departures from edge-on occur among transit singles.

This trend agrees qualitatively with the intrinsic mutual inclination widths reported by \citetalias{2020AJ....159...38M}. They found $\sigma=11.8^{+12.7}_{-5.5}\,\mathrm{deg}$ for their full sample, $\sigma=3.9^{+4.8}_{-2.1}\,\mathrm{deg}$ for multis, and $\sigma>23^\circ$ for singles (all at 68\% confidence).
For small mutual inclinations $\theta$, $\Delta i$ measures the absolute value of one component of the tilt. Averaging over uniformly distributed tilt directions gives $\langle\Delta i\rangle\simeq(2/\pi)\langle\theta\rangle$.
In the small-angle limit of our model (Section~\ref{sec:analysis}), the distribution of $\theta$ approaches a Rayleigh distribution with scale $\sigma$, so $\langle\Delta i\rangle\simeq\sqrt{2/\pi}\,\sigma$. The sample means of $\Delta i$ given above thus correspond to $\sigma\sim16^\circ$ for the full sample, $\sim5^\circ$ for transit multis, and $\sim23^\circ$ for transit singles.

\section{Complex Calculation}\label{sec:analysis}

\newcommand{\dast}{D_\mathrm{ast}}
\newcommand{\dastj}{D_{\mathrm{ast},j}}

We now better quantify the difference between transit singles and multis discussed above.
Gaia constrains the orientation of the outer orbit, but the transits leave the longitude of the inner ascending node unconstrained.
In addition, the likelihood for $\iout$ derived from a Gaia orbital solution can be non-Gaussian and hence poorly described by a single error bar.
With only eight singles and five multis, the mean $\Delta i$ in each group is subject to sampling uncertainty.
We therefore use a likelihood analysis to infer the distribution of true mutual inclinations, marginalizing over the relative node and accounting for the uncertainty in each Gaia orbit.

\begin{figure*}[!htbp]
\centering
\includegraphics[width=0.70\linewidth]{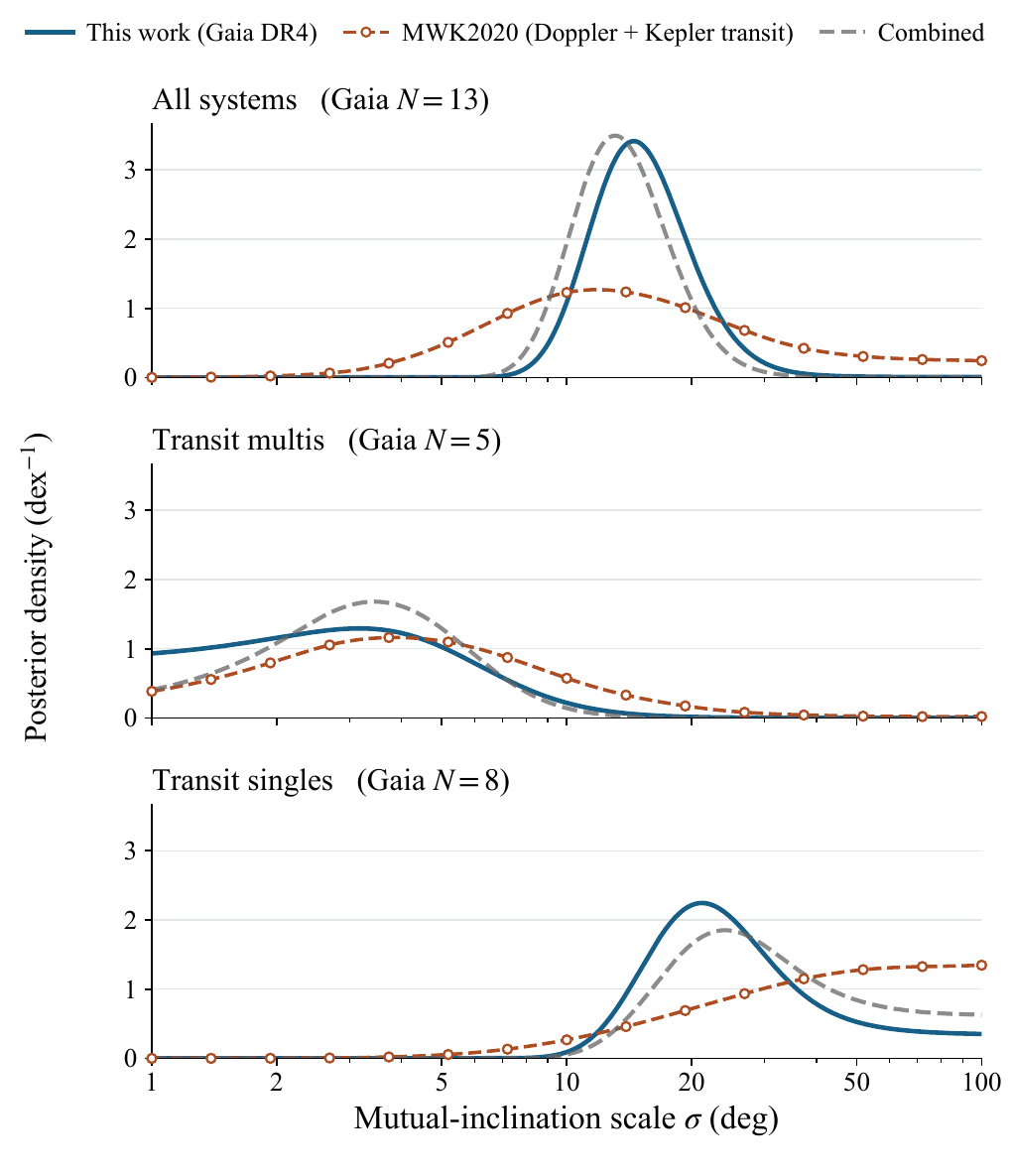}
\caption{Posterior density of the mutual inclination width $\sigma$ for all hosts assuming a common width (top), transit multis (middle), and transit singles (bottom). Blue curves show the posteriors inferred from the Gaia DR4 orbital solutions. Orange circles are derived from the fraction of simulations that reproduce the observed transit count at each trial width in Figure~4 of \citetalias{2020AJ....159...38M}. The orange dashed curves interpolate the log likelihood in $\log\sigma$. Gray dashed curves show the combined posteriors, with Kepler-94 omitted from the Gaia sample only for this calculation. Each curve is normalized to unit area in $\log_{10}\sigma$.}
\label{fig:mwk-gaia}
\end{figure*}

\subsection{Model and Likelihood}

Following \citetalias{2020AJ....159...38M}, we model the mutual inclination $\theta$ between the inner and outer orbits with a von Mises--Fisher distribution \citep[see also][]{2009ApJ...696.1230F}, whose probability density per unit solid angle is proportional to $\exp(\kappa\cos\theta)$. Since the solid-angle element is $\sin\theta\,\mathrm{d}\theta\,\mathrm{d}\phi$, where $\phi$ is the azimuthal angle, the corresponding probability density in $\theta$ is proportional to $\sin\theta\,\exp(\kappa\cos\theta)$.
Roughly speaking, the distribution can be regarded as a Gaussian restricted to a sphere: for two unit vectors $\bm{x}$ and $\bm{\mu}$ with $|\bm{x}|=|\bm{\mu}|=1$ representing the outer- and inner-orbit angular-momentum vectors, respectively, the ``Gaussian'' would look like
$\exp(-\kappa|\bm{x}-\bm{\mu}|^2/2)\propto\exp(\kappa\bm{x}\cdot\bm{\mu})=\exp(\kappa\cos\theta)$.
Thus, the model assumes isotropy about the inner-orbit angular-momentum vector: at fixed $\theta$, there is no preferred azimuthal ($\phi$) direction for the outer-orbit angular-momentum vector.\footnote{The was implicit in the estimate in Section~\ref{sec:simple-calculation}; for small $\theta$, the line-of-sight misalignment $\Delta i$ and nodal misalignment $\Delta \Omega$ would thus have similar magnitudes as a population. If a collection of systems consistently had small $\Delta i$ but large $\Delta \Omega$, then the mutual tilts would have to preferentially point in a particular azimuthal direction, which we consider physically unlikely.}
We infer $\sigma=\kappa^{-1/2}$ as the characteristic width. For small $\sigma$, the distribution of $\theta$ approaches a Rayleigh distribution with scale $\sigma$, $p(\theta)\propto\theta\exp(-\kappa\theta^2/2)$.

We take the inner inclination to be $90^\circ$ in every system. Then $\cos\theta=\sin\iout\cos\Delta\Omega$, where $\Delta\Omega$ is the difference in longitude between the ascending nodes. Integrating over $\Delta\Omega$ gives the probability density for $\iout$:
\begin{equation}
  p(\iout|\sigma)=\frac{\kappa}{2\sinh\kappa}\,\sin\iout\,I_0(\kappa\sin\iout),
\end{equation}
where $I_0$ is the modified Bessel function of the first kind of order zero.
The marginal likelihood of the astrometric data $\dast$ for $N$ independent hosts is then
\begin{align}
  p(\dast|\sigma)
  &= \prod_{j=1}^{N}\int_0^\pi
     p(\dastj|\ioutj)\,p(\ioutj|\sigma)\,{\rm d}\ioutj .
  \label{eq:ast-likelihood}
\end{align}
Here $\dastj$ denotes the Gaia catalog orbit for host $j$, and $\ioutj$ is its outer-orbit inclination. Each host contributes one factor, regardless of the number of inner planets.

To evaluate $p(\dastj|\ioutj)$ we use the orbital parameters and their published covariance.
For nine hosts, we use the four Thiele--Innes constants $(A,B,F,G)$ and their positive-definite covariance matrix from the \texttt{OrbitalAlternative} solution. We use a four-dimensional Gaussian likelihood for $(A,B,F,G)$ and integrate over $a_0$, the argument of periastron, and the longitude of the ascending node. We adopt uniform priors on both angles.
For the other four hosts, we use a bivariate Gaussian likelihood for $(a_0,\iout)$ with the catalog covariance and integrate over $a_0$.
For TOI-929, TOI-1736, and WASP-132, we use the \texttt{Orbital} solutions because no \texttt{OrbitalAlternative} solutions are available.
For TOI-1533, we use the $(a_0,\iout)$ covariance from the \texttt{OrbitalAlternative} solution because its Thiele--Innes correlation matrix has an entry greater than unity.
For all hosts, we adopt a half-normal prior with a scale of 2~mas on $a_0$, the angular semimajor axis of the photocenter orbit. The inferred values of $\sigma$ are insensitive to this choice of scale.
For each trial width $\sigma$, we integrate over each $\ioutj$ in Equation~(\ref{eq:ast-likelihood}) using Gauss--Legendre quadrature.

\subsection{Results}\label{sec:results}

\begin{deluxetable*}{lcccccc}[!ht]
\tabletypesize{\small}
\setlength{\tabcolsep}{3pt}
\tablewidth{0pt}
\tablecaption{Mutual inclination widths for all systems, transit multis, and transit singles\label{tab:inclination-widths}}
\tablehead{
  \colhead{Analysis} & \colhead{$N_{\rm multi}$} & \colhead{$N_{\rm single}$} &
  \colhead{$\sigma_{\rm all}$} & \colhead{$\sigma_{\rm multi}$} & \colhead{$\sigma_{\rm single}$} &
  \colhead{$P(\sigma_{\rm single}>\sigma_{\rm multi})$} \\
  \colhead{} & \colhead{} & \colhead{} & \colhead{(deg)} & \colhead{(deg)} & \colhead{(deg)} & \colhead{(\%)}
}
\startdata
Gaia DR4 (main analysis)                  & 5 & 8 & $15\,[12,20]$ & $2.9\,[1.5,5.5]$ & $24\,[17,43]$ & 99.8 \\
Uniform prior on $\sigma$                 & 5 & 8 & $16\,[12,22]$ & $4.1\,[1.6,7.9]$ & $32\,[19,70]$ & 99.3 \\[4pt]
Excluding K2-284, TOI-756, and TOI-5614   & 5 & 5 & $13\,[10,17]$ & $2.9\,[1.5,5.5]$ & $21\,[14,40]$ & 99.6 \\
TIC~390586021 as a transit single         & 4 & 9 & $15\,[12,20]$ & $2.3\,[1.3,4.9]$ & $21\,[15,33]$ & 99.6 \\
Literature inclination for HD~50554~b     & 5 & 8 & $17\,[13,22]$ & $3.0\,[1.5,6.6]$ & $24\,[17,43]$ & 99.1 \\[4pt]
Gaia DR4 + \citetalias{2020AJ....159...38M} & 5 & 7 & $13\,[10,18]$ & $3.2\,[1.8,5.4]$ & $29\,[18,58]$ & 99.97
\enddata
\tablecomments{$N_{\rm multi}$ and $N_{\rm single}$ count Gaia hosts. Widths are posterior medians with central 68\% credible intervals in brackets. For $\sigma_{\rm all}$ we assume a common width for singles and multis. The prior on each width is log-uniform from $1^\circ$ to $100^\circ$ except in the second row, where it is uniform from $0^\circ$ to $100^\circ$. The last row combines the Gaia sample, omitting Kepler-94, with the transit counts of \citetalias{2020AJ....159...38M}.}
\end{deluxetable*}

The blue curves in Figure~\ref{fig:mwk-gaia} show the posteriors for $\sigma$ inferred from the Gaia DR4 orbital solutions using a log-uniform prior from $1^\circ$ to $100^\circ$, so $p(\sigma|\dast)\propto p(\dast|\sigma)/\sigma$ over this range. The top, middle, and bottom panels show all 13 systems, the five transit multis, and the eight transit singles, respectively, assuming a common width within each sample.
We find $\sigma=15^{+5}_{-3}\,\mathrm{deg}$ (median and central 68\% credible interval) for the full sample, indicating that these systems are substantially more coplanar than an isotropic population, but typically less flat than the Solar System.
In contrast, systems with inner transit multis are flat out to the outer orbit with $2.9^{+2.7}_{-1.4}\,\mathrm{deg}$, while larger mutual inclinations are more typical for systems with inner transit singles ($24^{+19}_{-7}\,\mathrm{deg}$).
The same trend holds with a uniform prior on $\sigma$. The first and second rows of Table~\ref{tab:inclination-widths} summarize these estimates.

Our Gaia-based results are quantitatively consistent with those of \citetalias{2020AJ....159...38M}, who combined the occurrence rate of outer cold Jupiters in systems hosting inner super-Earths with the number of systems in which both transit.
The orange circles and dashed curves in Figure~\ref{fig:mwk-gaia} show the posteriors inferred from their transit counts using the same log-uniform prior.
For reference, we also performed a combined analysis by multiplying the two likelihoods, excluding the shared system Kepler-94 from the Gaia sample to keep the samples independent.
The gray dashed curves in Figure~\ref{fig:mwk-gaia} show the combined posteriors, which are summarized in the last row of Table~\ref{tab:inclination-widths}.

Some of our observed transit singles may be ``true transit multis'' in which multiple inner planets transit but only one has been detected.
\citetalias{2020AJ....159...38M} (Section~7.4) provided an empirical estimate that such ``missed transit multis'' made up a modest fraction ($\lesssim 10\%$) of the observed transit singles in their Kepler prime mission sample, but this fraction may be higher for our TESS and K2 systems given the lower sensitivity to additional transits.
If these missed transit multis have typical inner--outer mutual inclinations comparable to those of the observed transit multis or, more generally, smaller than those of the observed transit singles as a whole,
the remaining systems in which only one inner planet actually transits (``true transit singles'') should have an even broader mutual-inclination distribution.
This might explain why the \citetalias{2020AJ....159...38M} analysis in the bottom panel of Figure~\ref{fig:mwk-gaia} favors even larger $\sigma$ for Kepler transit singles, which are presumably less likely than ours to be missed transit multis.
That said, we cannot rule out a population of missed transit multis with large inner--outer mutual inclinations (see also Section~\ref{sec:discussion}).

\begin{figure*}[!htbp]
\centering
\includegraphics[width=\linewidth]{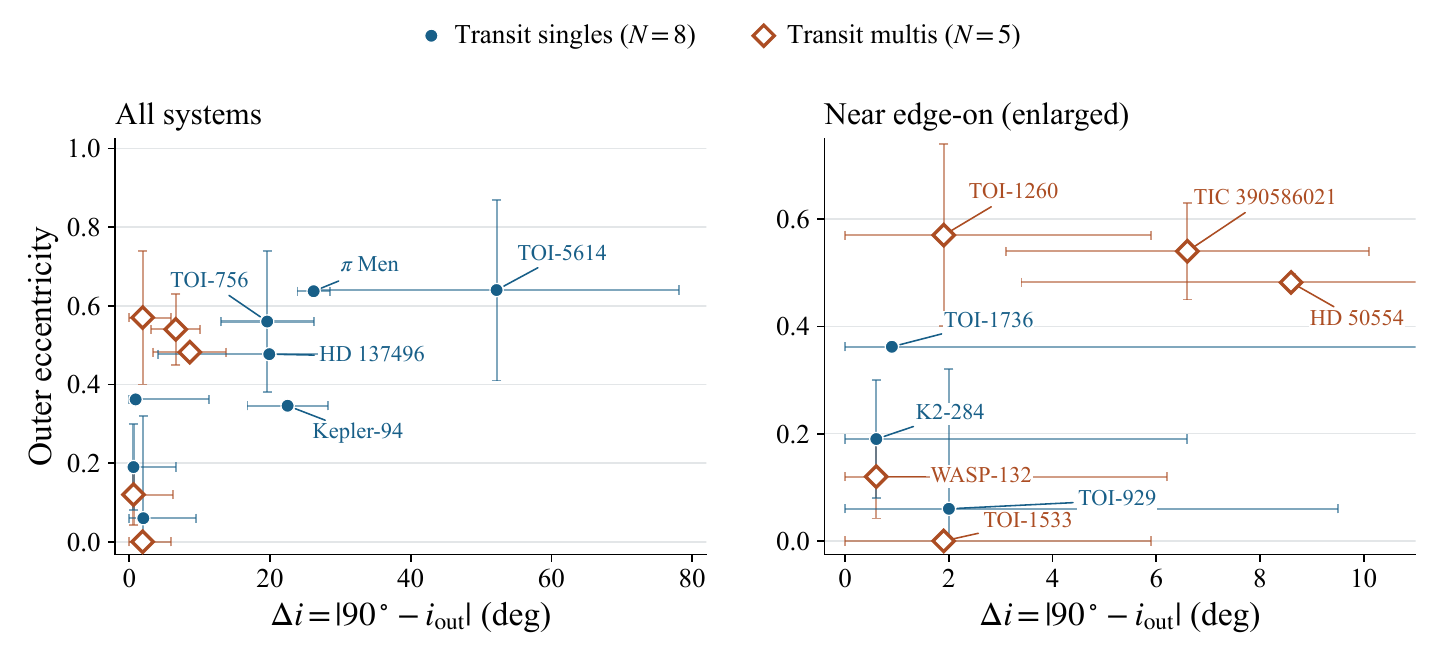}
\caption{Eccentricity versus departure from edge-on, $\Delta i=|90^\circ-\iout|$, for the outer companions in Table~\ref{ref:sample}. We use the Gaia DR4 inclination and its uncertainty for every companion. For eccentricities and their uncertainties, we use literature values when available and Gaia DR4 values otherwise. Blue circles denote transit singles and white diamonds outlined in orange denote transit multis. Error bars are restricted to the physical ranges of $e$ and $\Delta i$. The right panel shows an enlarged view near edge-on.}
\label{fig:eccentricity-delta-i}
\end{figure*}

\subsection{Tests for Robustness}\label{sec:robustness}

\paragraph{Nature of the Outer Companions}

As noted in Table~\ref{ref:sample}, the outer companions to K2-284, TOI-756, and TOI-5614 --- which all orbit transit singles --- could have stellar masses. We reran the same analysis as in Section~\ref{sec:results} excluding these three systems and found that results remain consistent, as shown in the third row of Table~\ref{tab:inclination-widths}.

\paragraph{Classification of Transit Multis}

If some of our ``transit multis'' are misclassified because of false positives, the trend we find may be weaker.
Four of the five systems classified as transit multis in Table~\ref{tab:inner-planets} are likely to be genuine transit multis, with RV mass measurements or upper limits for at least two inner planets in each system \citep{Grieves_2025,2023MNRAS.519.1437L,2026A&A...713A..22M,2026AJ....172...72L}.
Only TIC~390586021 depends on an unconfirmed second transit signal for its classification as a multi. 
We reran the same analysis as in Section~\ref{sec:results} classifying this system as a transit single and found that our conclusion does not change, as shown in the fourth row of Table~\ref{tab:inclination-widths}.

\paragraph{Alternative Orbital Solutions}

Appendix Table~\ref{tab:gaia-orbits} summarizes the available Gaia orbital solutions, including joint fits to astrometry and RVs and fits with priors from published RV orbits (in some cases with an additional acceleration term).
The inclinations generally agree, with a few notable discrepancies.
For $\pi$~Men~b, most Gaia orbital solutions and previous studies indicate that its orbit is significantly misaligned with that of the inner transiting planet \citep[e.g.,][]{Xuan_2020,Damasso_2020,De_Rosa_2020,Venner_2021,Piccinini_2026}, but the Gaia \texttt{RvCombined} solution alone gives a nearly edge-on orbit ($\iout=90^\circ\pm7^\circ$).
Assuming negligible companion light, we find that this edge-on solution implies an RV semi-amplitude of $210\,\mathrm{m\,s^{-1}}$, larger than the published values of $\sim195\,\mathrm{m\,s^{-1}}$ \citep[e.g.,][]{Damasso_2020,Piccinini_2026}.
This discrepancy makes the \texttt{RvCombined} solution for $\pi$~Men~b questionable.
For HD~50554~b, \citet{Xiao_2023} found $\iout=61^\circ\pm12^\circ$, farther from edge-on than the Gaia estimate, albeit with modest significance. Adopting their inclination and uncertainty changes the inferred difference between transit singles and multis only slightly (fifth row of Table~\ref{tab:inclination-widths}).

\paragraph{Inclination-dependent Selection}

We have not modeled how the detectability of a Gaia orbit depends on its inclination.
For long-period, high-significance orbits from the Gaia DR4 exoplanet pipeline, the distribution of $\cos i$ is roughly uniform over most of its range, with a shallow deficit near edge-on particularly among orbits with small mass functions \citep[][Figures~4 and~A.7]{sahlmann2026gaiadatarelease4}.
Since the inner planets in our sample transit, preferentially missing edge-on outer orbits could bias $\sigma$ slightly upward. We expect this bias to be modest given the size of the deficit in the published distributions.

Moreover, for inclination-dependent selection to account for the observed difference in widths, it would have to differ between transit singles and multis.
The $G$ magnitudes span 5.54--13.77 (median 12.51) for transit singles and 6.73--12.61 (median 11.59) for transit multis. The corresponding $G_{\rm BP}-G_{\rm RP}$ colors span 0.75--2.33 (median 1.38) and 0.73--1.63 (median 1.26).
Given the overlap in color and magnitude, we expect the inclination dependence of Gaia's sensitivity to be similar for the two samples.
We therefore consider the conclusion that $\sigma_{\rm single}>\sigma_{\rm multi}$ more robust to this selection effect than the individual estimates of $\sigma$.

\section{Discussion}\label{sec:discussion}

The mutual inclination width of $\sigma=15^{+5}_{-3}\,\mathrm{deg}$ inferred from the entire sample implies that super-Earth--cold Jupiter systems tend to be flat, but often exhibit significantly larger inner--outer orbital misalignments than in the Solar System.
While our main inference focused on mutual inclinations, the outer orbital eccentricities also available from Gaia DR4 provide clues to the origin of such large misalignments (see Section~9.4 of \citetalias{2020AJ....159...38M}).
As shown in Figure~\ref{fig:eccentricity-delta-i}, systems showing substantial misalignments with $\Delta i \gtrsim 20^\circ$ --- all transit singles --- have eccentric outer orbits with $e\gtrsim 0.3$.
This suggests that the excitation of larger mutual inclinations is associated with the process that excites eccentricities as well. Dynamical instability \citep[e.g.,][]{2008ApJ...686..580C,2008ApJ...686..603J,2021MNRAS.508..597P} and secular interactions with other planets \citep[e.g.,][]{2011Natur.473..187N,2011ApJ...735..109W} or a binary companion \citep[e.g.,][]{1997Natur.386..254H,2008ApJ...683.1063T} offer natural possibilities, while formation in a warped disk \citep[e.g.,][]{2017AJ....153...60M,2018MNRAS.477.5207Z} may not readily explain this connection.

In contrast, the inner orbits in systems with multiple detected transiting planets are remarkably well aligned with the outer orbits, with $\sigma=2.9^{+2.7}_{-1.4}\,\mathrm{deg}$. Low eccentricities \citep{2015ApJ...808..126V} and low mutual inclinations \citep{2014ApJ...790..146F,Lassmann_2026} within short-period systems imply that these inner systems have remained relatively unperturbed after formation in the protoplanetary disk. The near coplanarity we find between the inner and outer orbits naturally fits into this picture, and our Solar System appears to be one such quiet example. This may not be surprising, except perhaps that some of the companions to transit multis have high orbital eccentricities up to $\sim 0.6$.
Eccentricity excitation in the outer system does not appear to disrupt the inner system in every case.

Correspondingly, the remaining transit singles have even higher mutual inclinations than in the full sample, with $\sigma=24^{+19}_{-7}\,\mathrm{deg}$.\footnote{As discussed in Section~\ref{sec:results}, this estimate may underestimate $\sigma$ for true transit singles.}
Multiple lines of evidence from Kepler, including transit duration distributions \citep{2016PNAS..11311431X,2019AJ....157...61V,2019AJ....157..198M}, transit multiplicities \citep{2019MNRAS.490.4575H,2020AJ....160..276H}, and the incidence of transit timing variations \citep{2018ApJ...860..101Z}, suggest that many --- perhaps most --- transit singles belong to multiplanetary systems, and that transit singles are dynamically hotter than transit multis, with typically higher eccentricities and larger mutual inclinations among the inner planets \citep[see][for a review]{2021ARA&A..59..291Z}.
The eccentricity--$\Delta i$ connection in Figure~\ref{fig:eccentricity-delta-i}, which indicates excitation of the outer orbits, therefore suggests a link between the dynamical excitation of the inner and outer systems. This link may be causal or may arise from a shared origin. For example, planet--planet scattering that raised the eccentricities of the outer giants could also have brought them into close encounters with the inner planets \citep[e.g.,][]{2017AJ....153..210H,2017MNRAS.468.3000M,2020MNRAS.498.5166P}. Secular perturbations from an eccentric, inclined outer giant could also excite the mutual inclinations of the inner planets \citep[e.g.,][]{2017AJ....153...42L,2018MNRAS.478..197P}. Or perturbations from a distant stellar companion might cause the entire system to become dynamically hot \citep{2015Natur.524..439T,2017MNRAS.468.3000M}.
In either case, this link highlights the importance of understanding the inner and outer planetary systems as parts of a single dynamical architecture, rather than as separate inner/outer regions.

From this perspective, our results suggest at least two contrasting architectures: systems that remain nearly coplanar even when the outer orbit is eccentric, and systems that are dynamically hot throughout.
If these two architectures dominate the population,
any transit singles in which further observations reveal additional transiting inner planets would tend to have small $\Delta i$.
Alternatively, some of our transit singles with large $\Delta i$ might (also) turn out to be transit multis with misaligned outer giants, a possibility our analysis does not rule out.
The existence of such ``inner-coplanar, outer-misaligned'' systems would not, by itself, alter the evidence for the two types of architectures outlined above.
If they turn out to be common, however, we would need to explain why their inner systems are more likely to be classified as transit singles than those with aligned outer giants, in both our sample and the Kepler sample analyzed by \citetalias{2020AJ....159...38M}.
Perhaps they exhibit less uniformity in planet radii \citep[cf.][]{2018AJ....155...48W}, making some transits easier to miss, or the inner systems may be less compact, making their longer-period planets harder to detect in transit.
Such a population, if established, may point to an even more intricate link between the inner and outer systems, one that is not necessarily purely dynamical.

\begin{acknowledgments}
This work has made use of data from the European Space Agency (ESA) mission \textit{Gaia} (\url{https://www.cosmos.esa.int/gaia}), processed by the \textit{Gaia} Data Processing and Analysis Consortium (DPAC, \url{https://www.cosmos.esa.int/web/gaia/dpac/consortium}).
Funding for the DPAC has been provided by national institutions, in particular the institutions participating in the \textit{Gaia} Multilateral Agreement.

Work by KM was supported by JSPS KAKENHI grant Nos.~25K07387, 26K22393, and 26H02074.
The author used Codex (OpenAI) to assist with language editing and improving the clarity of the manuscript. The author takes full responsibility for the content of the manuscript.
\end{acknowledgments}





%
\facilities{Gaia, Kepler (prime and K2), TESS, Exoplanet Archive}

\software{\texttt{jnkepler} \citep{2025ascl.soft05006M}}


\clearpage
\appendix

\section{Gaia Orbital Solutions for the Outer Companions}

Table~\ref{tab:gaia-orbits} compares the astrometric orbits in Table~\ref{ref:sample} with other Gaia DR4 solutions, including those that incorporate RV data.

\begin{deluxetable*}{llrrrrr}[!ht]
\tabletypesize{\footnotesize}
\tablewidth{0pt}
\tablecaption{Comparison of Gaia DR4 orbital solutions for the outer companions\label{tab:gaia-orbits}}
\tablehead{
  \colhead{Host} & \colhead{Solution} & \colhead{$P$} & \colhead{$e$} &
  \colhead{$\iout$} & \colhead{Companion mass} & \colhead{$\Delta i$} \\
  \colhead{} & \colhead{} & \colhead{(d)} & \colhead{} &
  \colhead{(deg)} & \colhead{($M_{\rm Jup}$)} & \colhead{(deg)}
}
\startdata
WASP-132 & O-S & $1721\pm224$ & $0.19\pm0.22$ & $89.4\pm5.6$ & $5.2\,[4.7,5.6]$ & $0.6^{+5.6}_{-0.6}$ \\
 & RV prior & $1820\pm43$ & $0.110^{+0.067}_{-0.061}$ & $88.41^{+0.87}_{-0.94}$ & $5.12$ & $1.59^{+0.94}_{-0.87}$ \\[4pt]
K2-284 & O & $1681\pm250$ & $0.19\pm0.11$ & $90.6\pm6.0$ & $[6.0,515.7]$ & $0.6^{+6.0}_{-0.6}$ \\
 & A & $1683\pm240$ & $0.193\pm0.092$ & $90.7\pm5.3$ & \nodata & $0.7^{+5.3}_{-0.7}$ \\[4pt]
TOI-1736 & O & $567\pm20$ & $0.16\pm0.41$ & $89.1\pm10.4$ & $[8.1,1174.6]$ & $0.9^{+10.4}_{-0.9}$ \\
 & RV prior & $571.25^{+0.46}_{-0.45}$ & $0.3685\pm0.0021$ & $89.3^{+2.3}_{-1.0}$ & $9.98$ & $0.7^{+1.0}_{-0.7}$ \\
 & RV prior + acc. & $571.25^{+0.45}_{-0.46}$ & $0.3685\pm0.0021$ & $57.5^{+60.4}_{-2.6}$ & $5.88$ & $32.5^{+2.6}_{-32.5}$ \\[4pt]
TOI-1260 & O & $1595\pm195$ & $0.57\pm0.17$ & $88.1\pm4.0$ & $2.8\,[2.6,3.1]$ & $1.9^{+4.0}_{-1.9}$ \\
 & A & $1585\pm164$ & $0.561\pm0.160$ & $88.0\pm3.5$ & \nodata & $2.0^{+3.5}_{-2.0}$ \\[4pt]
TOI-1533 & A & $2290\pm189$ & $0.000\pm0.002$ & $88.1\pm4.0$ & $9.1\,[8.4,9.6]$ & $1.9^{+4.0}_{-1.9}$ \\[4pt]
TOI-929 & O-S & $1644\pm201$ & $0.06\pm0.26$ & $92.0\pm7.5$ & $2.1\,[2.0,2.4]$ & $2.0^{+7.5}_{-2.0}$ \\[4pt]
TIC 390586021 & O & $828\pm10$ & $0.54\pm0.09$ & $96.6\pm3.5$ & $9.9\,[9.2,10.5]$ & $6.6\pm3.5$ \\
 & A & $828\pm9$ & $0.540\pm0.078$ & $96.5\pm3.2$ & \nodata & $6.5\pm3.2$ \\[4pt]
HD 50554 & A & $1278\pm50$ & $0.35\pm0.17$ & $81.4\pm5.2$ & $[3.6,1009.3]$ & $8.6\pm5.2$ \\
 & Joint & $1222.62^{+1.46}_{-1.45}$ & $0.481\pm0.016$ & $86.1^{+4.8}_{-4.6}$ & \nodata & $3.9^{+4.6}_{-3.9}$ \\
 & RV prior & $1296^{+31}_{-30}$ & $0.496^{+0.030}_{-0.029}$ & $81.9^{+2.1}_{-1.9}$ & $3.91$ & $8.1^{+1.9}_{-2.1}$ \\[4pt]
TOI-756 & O & $1389\pm56$ & $0.56\pm0.18$ & $109.6\pm6.6$ & $[4.1,416.0]$ & $19.6\pm6.6$ \\
 & A & $1389\pm56$ & $0.554\pm0.178$ & $109.5\pm6.4$ & \nodata & $19.5\pm6.4$ \\[4pt]
HD 137496 & A & $499\pm11$ & $0.67\pm0.93$ & $109.9\pm15.8$ & \nodata & $19.9\pm15.8$ \\
 & Joint & $490.5^{+10.8}_{-10.7}$ & $0.38^{+0.20}_{-0.22}$ & $124.6^{+19.8}_{-18.3}$ & \nodata & $34.6^{+19.8}_{-18.3}$ \\
 & RV prior & $479.97^{+1.03}_{-1.05}$ & $0.4770\pm0.0040$ & $105.8^{+1.5}_{-2.5}$ & $8.20$ & $15.8^{+1.5}_{-2.5}$ \\[4pt]
Kepler-94 & O & $804\pm15$ & $0.53\pm0.17$ & $112.5\pm5.7$ & $11.0\,[9.7,12.3]$ & $22.5\pm5.7$ \\
 & A & $804\pm14$ & $0.527\pm0.158$ & $112.4\pm5.3$ & \nodata & $22.4\pm5.3$ \\
 & RV prior & $819.9\pm2.9$ & $0.50^{+0.19}_{-0.20}$ & $113.0^{+2.0}_{-1.3}$ & $8.81$ & $23.0^{+2.0}_{-1.3}$ \\[4pt]
HD 39091 ($\pi$ Men) & O-S & $2249\pm268$ & $0.626\pm0.032$ & $63.8\pm2.3$ & $[10.5,1045.4]$ & $26.2\pm2.3$ \\
 & A-S & $2172\pm210$ & $0.626\pm0.030$ & $63.3\pm2.1$ & \nodata & $26.7\pm2.1$ \\
 & Joint & $2088.04^{+0.88}_{-0.89}$ & $0.6591^{+0.0061}_{-0.0064}$ & $90.1^{+6.8}_{-7.0}$ & \nodata & $0.1^{+6.9}_{-0.1}$ \\
 & RV prior & $2088.80\pm0.39$ & $0.64198\pm0.00099$ & $62.293\pm0.030$ & $10.62$ & $27.707\pm0.030$ \\[4pt]
TOI-5614 & A & $899\pm33$ & $0.64\pm0.23$ & $142.2\pm25.9$ & $[5.7,581.9]$ & $52.2\pm25.9$
\enddata
\tablecomments{The first row for each host repeats the Gaia solution in Table~\ref{ref:sample}, including the NSS companion mass where available. Brackets enclose its 16th and 84th percentiles. O and A denote \texttt{Orbital} and \texttt{OrbitalAlternative}, and the suffix -S indicates the supplementary NSS catalog.
Joint denotes the Gaia DR4 \href{https://doi.org/10.17876/gaia/dr.4/139}{\texttt{RvCombined}} fit to epoch astrometry and ground-based RV time series. RV prior denotes the Gaia DR4 \href{https://doi.org/10.17876/gaia/dr.4/141}{\texttt{RvConstrained}} fit with priors from published RV elements, with an additional acceleration term for RV prior + acc. Masses on RV prior rows are taken from \texttt{m2\_lower}, computed assuming zero companion flux. The last column gives $\Delta i=|90^\circ-\iout|$ with uncertainties as in Table~\ref{ref:sample}.}
\end{deluxetable*}


\bibliography{ref}
\bibliographystyle{aasjournalv7}



\end{document}